\documentclass[manuscript=article]{achemso}

\usepackage{chemformula} 
\usepackage{hyperref}
\usepackage[T1]{fontenc} 
\usepackage{subcaption}
\usepackage{titlesec}

\author{Prabeen Kumar Pattnayak$^1$}
\author{Aloke Kumar$^1$}
\author{Gaurav Tomar$^1$}
\email{*gtom@iisc.ac.in}
\affiliation[Indian Institute of Science]
{$^1$Department of Mechanical Engineering, Indian Institute of Science, CV Raman Road, Bengaluru, Karnataka 560012, India}

\title[Equilibrium conformations of ring-type polymers in dilute solutions]
  {Equilibrium conformations of ring-type polymers in dilute solutions}

\abbreviations{IR,NMR,UV}

\begin{document}



\begin{abstract}
Scaling the monomer density profiles of topologically distinct macromolecules by $N/R_g^3$, where $N$ is the molecular weight and $R_g$ is the radius of gyration, leads to their collapse beyond a certain radial distance across different molecular weights within each topology. Based on this scaling, we introduce the normalized monomer density profile and elucidate its significance by investigating the conformational characteristics of seven topologically distinct macromolecules: linear, ring, linear[2]catenane, trefoil knot, linear[3]catenane, cyclic[3]catenane, and Borromean ring. The polymers are numerically modeled using molecular dynamics–multi-particle collision dynamics (MD–MPCD). We investigate the effect of mechanical interlocking on the radial monomer distributions by comparing the density profiles of the mechanically interlocked macromolecules with those of ring polymers. The normalized monomer density profiles of mechanically interlocked polymers are found to intersect those of ring polymers at radial distances of 0.65-0.8$R_g$ from the center of mass. Using this range as a reference, we distinguish two radial regimes: an inner and an outer region. Mechanical interlocking is found to significantly influence the radial monomer distributions of macromolecules in the inner region, whereas its effects are less pronounced in the outer region.
\end{abstract}


\section{Introduction}
Over the past two decades, there has been significant progress in the synthesis of mechanically interlocked polymers like linear[n]catenane, trefoil knot, cyclic[3]catenane, and many more\cite{sauvage2008molecular,evans2014progress,sauvage2017chemical,wu2017poly,haque2020synthesis,shahraki2020flowering,hoyas2020synthetic,liu2022polycatenanes,wang2026progress}. These macromolecules with unique intramolecular topologies are ubiquitous in a plethora of engineering applications, including extrusion-based 3D printing\cite{smith2026coarse}, switchable surfaces\cite{davis2010mechanically}, catalysis\cite{thordarson2003epoxidation}, drug delivery\cite{coti2009mechanised}, and molecular machines\cite{sauvage2008molecular}. Mechanically interlocked macromolecules have been shown to display distinctive behavior in various dynamical conditions. For instance, linear[2]catenane exhibits slip tumbling under shear flow\cite{farimani2024effects}. Trefoil knot shows nonmonotonic behavior in terms of shape, size, and other conformational characteristics at high Weissenberg numbers under shear flow\cite{liebetreu2018trefoil}. Linear catenanes have been shown to manifest a unique overstretching response for strong confinement\cite{chiarantoni2023linear}. Polymer solutions with mechanically interlocked macromolecules feature enhanced tumbling in shear flow and lower normal stress differences in extensional flow in comparison to that of linear polymers\cite{seyedi2026mechanically}. Mechanical interlocking has been shown to influence the temporal evolution of the spatial orientation of macromolecules under thermal fluctuations by slowing down their reorientational dynamics\cite{pattnayak2026reorientational}. It has been shown that the mechanical bonds can cause substantial topological contributions to the thermodynamic and rheological properties of poly[n]catenane melts\cite{rauscher2020thermodynamics,datta2025influence}. These novel properties of the mechanically interlocked macromolecules can be elucidated through their conformational characteristics.

Macromolecular conformation refers to the spatial configuration of monomers or internal segments of the macromolecules for a given chain connectivity\cite{wang201750th}, and is one of the fundamental aspects of polymer physics. It is the molecular basis underlying different macroscopic properties exhibited by polymeric materials\cite{wang201750th}, for example, viscoelasticity, one of the signature properties of polymeric liquids (both melts\cite{mckinley1999considere,kraft1999linear} and solutions\cite{rouse1953viscoelastic,katre2026elasto}), is a manifestation of the complex motion of the internal conformational degrees of the constituent macromolecules\cite{bird1987dynamics,larson1999structure,prakash2001rouse,samuel2002elasticity,pryamitsyn2006origins,zhan2025statistical,garcia2026molecular}. Conformational analysis has been proven to be valuable in understanding how intramolecular topology and entropy govern the organization of macromolecules under various confinements\cite{mitra2022topology,pande2024topology,roychoudhury2025entropic,bhandarkar2026entropic,doshi2026kinetics}. More recently, the coil-to-globule transition of polyzwitterion chains driven by temperature variation has been explained by analyzing their macromolecular conformations\cite{das2026temperature}. The role of sequence patterning and hydrodynamic interactions in internal organisation of macromolecules has been evaluated using conformational analysis of active–passive copolymers\cite{jangir2026hydrodynamic}. Monomer density profile, an important parameter quantifying macromolecular conformations, describes the spatial distribution of the constituent monomers of the polymer chain with respect to its center of mass. Unlike typical size descriptors, such as the radius of gyration, which quantify the overall spatial extent of a polymer, the monomer density profile provides further insight into its internal packing characteristics by distinguishing between densely and sparsely populated regions inside the macromolecule. Thermodynamic properties of the polymers, such as conformational entropy and free energy, can be calculated from the monomer density\cite{wang201750th}. In self-consistent field theory, the monomer density of the polymers is used to calculate the interaction potential\cite{wang201750th,fredrickson2005equilibrium}. Thus, studying the macromolecular monomer density profile is significant for comprehending numerous conformational and thermodynamic properties of the system.

There have been a few works focusing on conformations of mechanically interlocked polymers. It has been shown that the mean-square radius of gyration of linear[2]catenane and trefoil knot reduces by approximately $60\%$ when compared to the linear chain at constant molecular weight\cite{vargas2018communication,lei2021dimensional}. The conformations of the two constituent rings of linear[2]catenane are strongly dependent on solvent quality, along with depression in its $\theta$ temperature in comparison to the linear and ring polymers\cite{guo2023theta}. The conformational characteristics of the individual macrocycles within poly[n]catenane melts are shown to be distinct from those of ordinary ring polymers\cite{rauscher2020thermodynamics}. However, systematic studies featuring the effect of mechanical interlocking on the distribution of monomers around the center of mass within the macromolecule in solution, a fundamental aspect of mechanically bonded macromolecules, have been done scantily.

\begin{figure}[t]
\centering
\includegraphics[scale=1]{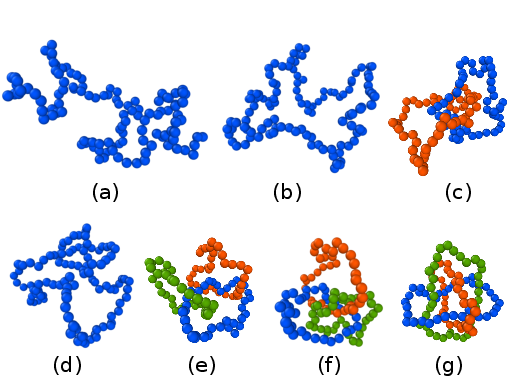}
\caption{Schematic representation of topologically distinct macromolecules: (a) linear, (b) ring, (c) linear[2]catenane, (d) trefoil knot, (e) linear[3]catenane, (f) cyclic[3]catenane, and (g) Borromean ring, all having the same molecular weight ($N \approx 112$). For visualization, OVITO\cite{stukowski2009visualization} has been used.}
\label{fig:schematic_topology}
\end{figure}

In this work, we investigate the conformational characteristics of seven topologically distinct macromolecules (see schematic in Figure \ref{fig:schematic_topology}): linear, ring, linear[2]catenane, trefoil knot, linear[3]catenane, cyclic[3]catenane, and Borromean ring, in the limit of infinite dilution under good solvent conditions. We use the hybrid molecular dynamics-multi-particle collision dynamics (MD-MPCD)\cite{malevanets1999mesoscopic,ripoll2005dynamic,westphal2014multiparticle,ghatage2013modeling,poblete2014hydrodynamics,pattnayak2024diffusion,huang2015thermostat,toneian2019hydrodynamic,clopes2022simulating} for performing the numerical simulations. First, we calculate the radius of gyration and geometrical shrinking factor of the polymers across various molecular weights to study the effect of mechanical interlocking on the spatial extents of the macromolecules. Following, we calculate the monomer density profile for the seven topologically distinct macromolecules and scale it to define the normalized monomer density profile. Subsequently, we use the normalized monomer density profiles to investigate the effect of excluded-volume interactions on the spatial distribution of monomers in linear and ring polymers by comparing our simulation results with theoretical predictions for ideal linear and Gaussian chains reported in literature\cite{wang201750th}. Finally, we elucidate the effect of mechanical interlocking on the radial distribution of monomers by examining the normalized monomer density profiles of the seven topologically distinct macromolecules. 

\section{Numerical Formulation}

We have used the generic coarse-grained bead-spring model, in which the polymer chain is modeled as a series of identical monomer beads of mass $M$ connected by springs. Good solvent condition is modeled by introducing the excluded-volume interactions between the monomers by using the Weeks-Chandler-Andersen (WCA) potential\cite{weeks1971role} as follows,
\begin{equation}
U_{WCA}(r) = 
    \begin{cases}
  4\varepsilon \left[ \left( \frac{\sigma_p}{r} \right)^{12} - \left( \frac{\sigma_p}{r} \right)^6 \right] + \varepsilon & $r $\leq 2^{1/6}\sigma_p$ $ \\
  0 & \text{otherwise}
\end{cases}
\end{equation}
where $\sigma_p$ is the diameter of a monomer, $r$ is the distance between two monomer beads and $\varepsilon = k_BT$ is the strength of interaction, where $k_B T$ is the Boltzmann constant times the absolute temperature. The adjoining monomers are connected by springs with the finitely extensible nonlinear elastic (FENE) potential, as follows,
\begin{equation}
    U_{FENE}(r) = 
\begin{cases}
  -\frac{1}{2} k r_0^2 \ln \left[ 1 - \left(\frac{r}{r_0}\right)^2 \right]   & $r $\leq r_0$ $ \\
  \infty & \text{otherwise}
\end{cases}
\end{equation}
where the standard Kremer-Grest parameters\cite{grest1986molecular,kremer1990dynamics} are used for the spring constant ($k = 30 k_BT / \sigma_p^2$) and maximum spring extension ($r_0 = 1.5 \sigma_p$). The stiffness of the polymer chain is modeled by using an angular potential\cite{halverson2011molecular,rauscher2018topological} as follows,
\begin{equation} \label{eqn:angle}
    U_{angle}(\theta) = \kappa ( 1 + \cos{ \theta } )
\end{equation}
where $\theta$ is the angle between the bonds connecting three neighboring monomer beads. $\kappa$ regulates the stiffness of the polymer chain and equals $1.5k_BT$\cite{halverson2011molecular,rauscher2018topological,gartner2019modeling}.

We have used the hybrid molecular dynamics-multi-particle collision dynamics (MD-MPCD)\cite{malevanets1999mesoscopic,westphal2014multiparticle,ghatage2013modeling,poblete2014hydrodynamics,huang2015thermostat,toneian2019hydrodynamic,clopes2022simulating} simulation method, in which the solvent is modeled explicitly as a set of non-interacting point particles of finite mass ($m$). The motion of MPCD particles is governed by alternating ballistic streaming and stochastic collisions. During the streaming interval of time $\delta t$, the positions ($r_i$) of the MPCD particles are updated as follows,
\begin{equation}
    \boldsymbol{r}_i( t + \delta t) = \boldsymbol{r}_i(t) + \delta t \boldsymbol{v}_i(t)
\end{equation}
where $\boldsymbol{v}_i$ is the particle velocity. During this streaming interval, the positions and velocities of the monomer beads are updated according to Newton's equations of motion, which are integrated numerically using the velocity-Verlet algorithm\cite{frenkel2023understanding,tuckerman1992reversible} with time step $\delta t_{MD}$. For the MPCD collision steps, the simulation box is divided into identical cubic cells of size ($a$) equals to diameter of the monomer beads ($a = \sigma_p$), and the velocities ($\boldsymbol{v}_i$) of the particles within the cells are updated stochastically using the momentum-conserving Andersen Thermostat (MPCD-AT)\cite{allahyarov2002mesoscopic}, as follows,
\begin{equation}
    \boldsymbol{v}_i(t + \delta t) = \textbf{v}_{cm}(t) + \boldsymbol{v}_i^{ran} - \Delta \textbf{v}_{cm}^{ran}
\end{equation}
where $\textbf{v}_{cm}$ is the center of mass velocity of the collision cell, $\boldsymbol{v}_i^{ran}$ is the velocity, the three components of which are selected randomly from a Gaussian distribution with variance $k_BT/m$ for the solvent particles and $k_BT/M$ for the monomer beads. Subtraction of $\Delta \textbf{v}_{cm}^{ran}$, which is the change in center of mass velocity of the collision cell due to the addition of $\boldsymbol{v}_i^{ran}$, ensures conservation of linear momentum. This way of modeling the solvent-monomer interaction by including the monomer beads in the stochastic collision of MPCD is often used in recent studies\cite{hegde2011conformation,jiang2013accurate,nikoubashman2017equilibrium,chen2017effect,chen2018coupling,chen2021nanoparticle} due to its benefit of avoiding spurious depletion forces\cite{padding2006hydrodynamic}. The collision cells are shifted before every collision step by a vector with the three components chosen randomly from $[-a/2,a/2]$ to ensure Galilean invariance\cite{ihle2001stochastic}. We perform the simulations with the MPCD-AT routines in LAMMPS\cite{plimpton1995fast,LAMMPS}(Chen et al.\cite{chen2018coupling,2017GitHub}).

The dynamic properties of the MPCD solvent are determined by the average density of solvent ($\rho_s = 5 m / \sigma_p^3$), and the MPCD time step ($\delta t = 0.09\tau$), where $\tau$ is the intrinsic unit of time equals $\sqrt{m\sigma_p^2/k_BT}$. The mass of a monomer bead ($M$) is selected as 5$m$ to match the MPCD particle density. The resulting dynamic viscosity ($\eta$) and the corresponding Schmidt number ($Sc$) of the MPCD solvent are $4 \tau k_BT / \sigma_p^3$ and 12, respectively.
The molecular dynamics time step ($\delta t_{MD}$) equals $0.002\tau$. The size of the cubic periodic box is selected considering the size of the polymers\cite{hegde2011conformation,chen2017effect}. Box size ($L$) equals $42 \sigma_p$ for the molecular weight of $48$ monomers, $54\sigma_p$ for the set of molecular weights of $\{63,64,87,88\}$ monomers, $60 \sigma_p$ for set of the molecular weight of $\{111,112\}$ monomers, $72\sigma_p$ for the set of molecular weight of $\{152,153\}$ monomers, $86\sigma_p$ for the set of molecular weight of $\{200,201\}$ monomers, and $98\sigma_p$ for the molecular weight of $312$ monomers. Periodic boundary conditions are applied in all directions. The equilibration simulation run is performed for $2\times10^7$ MD time steps. The results are time averaged over $5\times10^8$ MD time steps and ensemble-averaged over five system replicas, each with a distinct set of random velocities at the beginning of the simulation and during the stochastic collision, both taken from the Maxwell-Boltzmann distribution. The measured parameters are expressed using the reduced units: energy scale $k_B T$, length scale $\sigma_p$, and mass scale $m$. Some of the simulation snapshots from the present work are shown in Figure S1 in the supplemental material.

\section{Results and Discussion}
\subsection{Effect of mechanical interlocking on spatial extent of macromolecules} \label{sec:RoG}
\begin{figure}[t]
\centering
\includegraphics[scale=1]{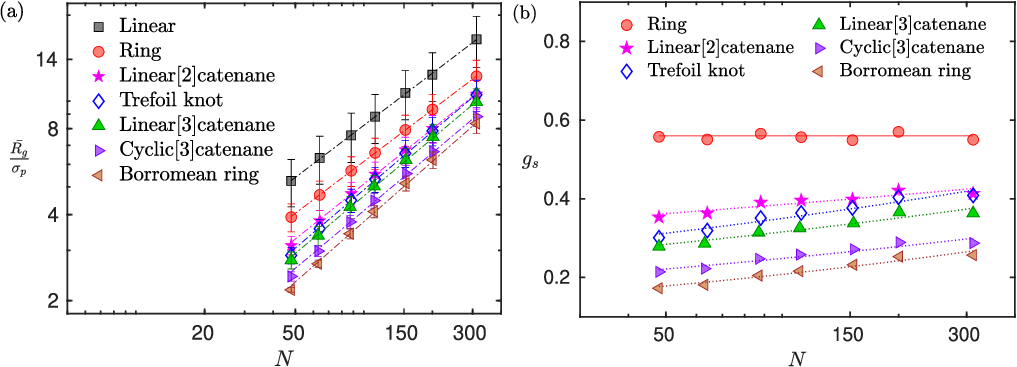}
\caption{Variation of (a) radius of gyration ($\Bar{R_g} = \langle R_g^2 \rangle^{1/2}$) and (b) geometrical shrinking factor ($g_s$) with molecular weight ($N$) of the seven topologically distinct macromolecules. The dashed lines in (a) represent power-law fits, $R_g \sim N^{\nu}$, where $\nu$ is found to be 0.62 for linear, 0.6 for ring, 0.64 for linear[2]catenane, 0.68 for trefoil knot, 0.67 for both linear[3]catenane and cyclic[3]catenane, and 0.7 for Borromean ring. The red horizontal line in (b) represents the average $g_s$ of ring polymers. The dotted inclined lines in (b) signify the increasing trend of $g_s$ of mechanically interlocked macromolecules with an increase in $N$.}
\label{fig:RoG}
\end{figure}

The radius of gyration ($R_g$) is a measure of the mean spatial extent of the macromolecule from its center of mass, which follows a power-law variation with the molecular weight\cite{rubinstein2003polymer}, $R_g \sim N^{\nu}$. We compute the values of $R_g$ for the seven topologically distinct polymers across the range of molecular weights under consideration, and the corresponding power-law variations are shown in Figure \ref{fig:RoG}(a). For linear and ring polymers, the value of $\nu$ is found to be 0.62 and 0.6, respectively, in very good agreement with the reported values in the literature under good solvent conditions\cite{hegde2011conformation,smith1996dynamical,poling2015size,rubinstein2003polymer,vargas2018communication,cotton1974experimental,takano2012radii,wang201750th}. For linear[2]catenane, $\nu=0.64$ in the present work, which matches very well with the calculated values of 0.64 from $R_g$ vs $N$ plot ($N=48$ to $300$) of \citet{guo2023theta}, and 0.65 from $R_g$ vs $N$ plot ($N=40$ to $312$) of \citet{lei2021dimensional}. For the trefoil knot, $\nu$ is found to be $0.68$ in the present work, which is in very good agreement with the value of 0.68 reported by \citet{liebetreu2018trefoil}. For the macromolecules with three mechanically interlocked rings, the calculated values of $\nu$ in the present work are $0.67$ (linear[3]catenane), $0.67$ (cyclic[3]catenane), and $0.7$ (Borromean ring). The mean spatial extent of a macromolecule from its center of mass depends on its intramolecular topology, as evident by the comparison of the $R_g$ values of the topologically distinct polymers at constant molecular weights.
The relative spatial extent of the polymers with topological constraints in comparison to the linear chain at the same molecular weight can be calibrated by calculating the geometrical shrinking factor, $g_s$, defined as the ratio of the mean-square radius of gyration of a particular polymer to that of the linear chain with identical molecular weight, as follows\cite{rubinstein2003polymer,khabaz2014effect,chen1981monte,chen1983ring},
\begin{equation}
g_s = \frac{\langle R_{g}^2 \rangle}{\langle R_{g,l}^2 \rangle }(N=\mathrm{constant})    
\end{equation}
The variation of $g_s$ with molecular weight of the polymer chains is shown in Figure \ref{fig:RoG}(b). For ring polymers of different molecular weights, $g_s$ is found to be approximately equal to $0.56$ in the present work, in very good agreement with the theoretically predicted value of 0.568 (\citet{prentis1982spatial}), $0.526 \pm 0.05$ from neutron scattering experiments\cite{higgins1979studies}, and 0.559 from Monte-Carlo simulations\cite{bruns1976off}. There is a significant reduction in the spatial extent of the ring polymer due to the closed end. Furthermore, this reduction is even more pronounced for the other five topologies, namely, the linear[2]catenane, trefoil knot, linear[3]catenane, cyclic[3]catenane, and Borromean ring, owing to mechanical interlocking. Among these, the Borromean ring exhibits the greatest reduction in spatial extent, as evident from the corresponding $g_s$ values. There is a slight dependence of the computed values of $g_s$ on the molecular weight for the mechanically interlocked polymers, unlike the ring polymer. For the case of linear[2]catenane, the range of $g_s$ is found to be $0.35-0.42$ in the present work, which is close to the range $0.35-0.4$, reported by \citet{lei2021dimensional} for the molecular weights, $N = 40$ to $312$ using Langevin dynamics simulations. For the trefoil knot in the present work, the computed values of $g_s$ range from 0.3 to 0.4, matching well with the range of values: 0.37 ($N=63$) to 0.42 ($N=252$), obtained by \citet{vargas2018communication} using molecular dynamics simulations. For linear[3]catenane, cyclic[3]catenane, and Borromean ring, the values of $g_s$ for the molecular weights of 63, 87, 111, 153, and 201 are calculated by using the linear chain with molecular weights of 64, 88, 112, 152, and 200, respectively. In these cases, the effect of one extra or one less monomer in the polymer chain on the values of $R_g$ is considered to be negligible. Their ranges of $g_s$ are found to be $0.28-0.37$ (linear[3]catenane), $0.21-0.29$ (cyclic[3]catenane), and $0.17-0.25$ (Borromean ring).
 
\subsection{Scaling of monomer density profiles of macromolecules} \label{sec:MDP}
\begin{figure}
  \includegraphics[scale=1]{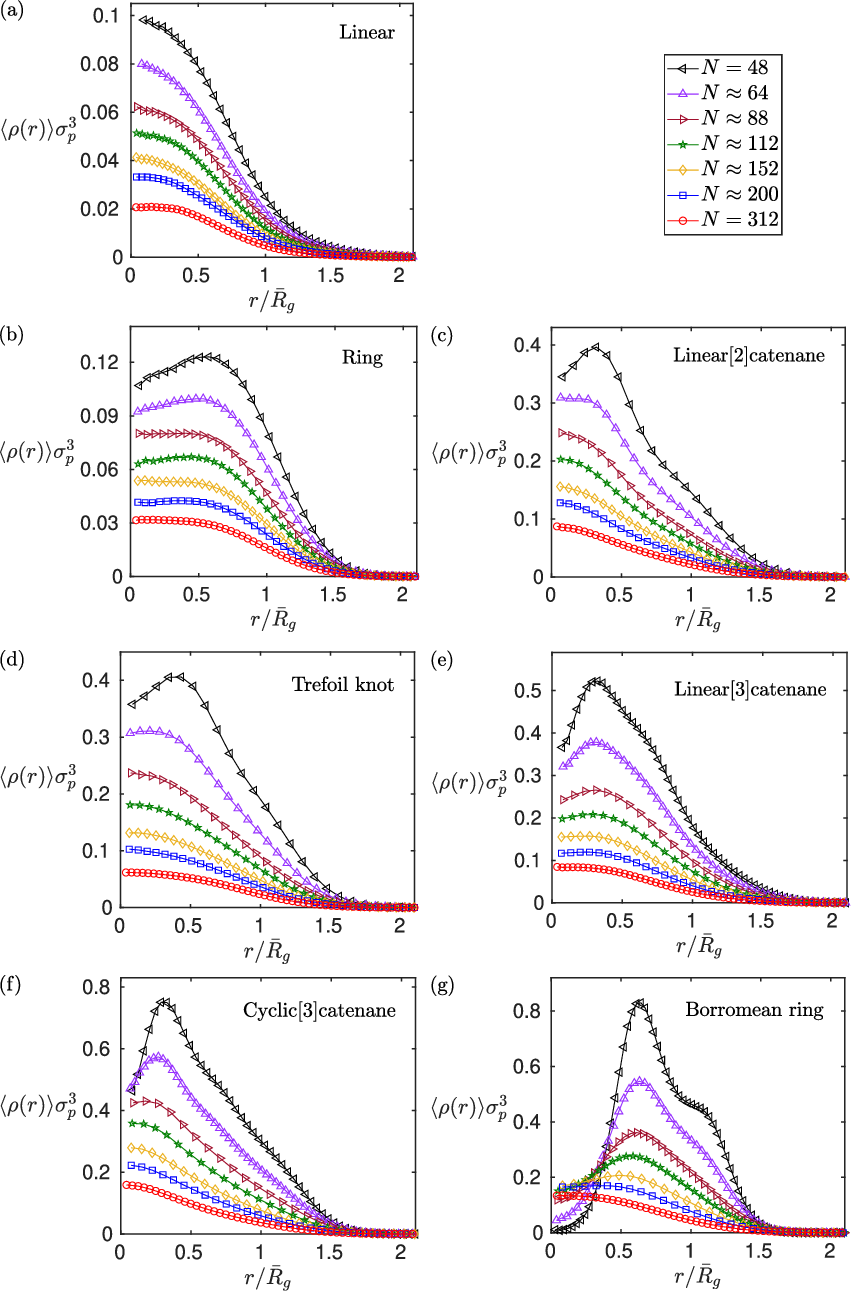}
\centering
  \caption{Monomer density profiles at different molecular weights: (a) linear, (b) ring, (c) linear[2]catenane, (d) trefoil knot, (e) linear[3]catenane, (f) cyclic[3]catenane, and (g) Borromean ring.}
  \label{fig:MDP_Twise}
\end{figure}

\begin{figure}
  \includegraphics[scale=1]{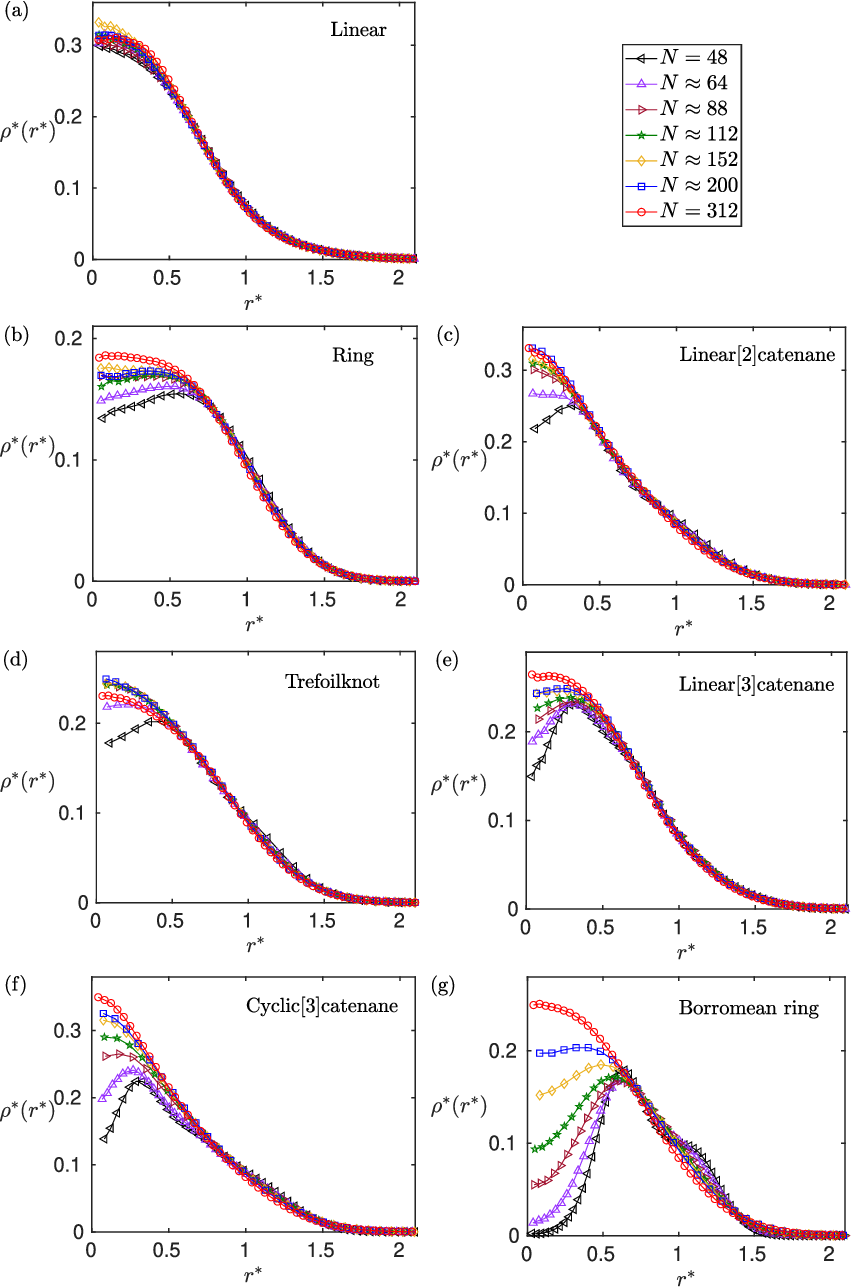}
\centering
  \caption{Normalized monomer density profiles at various molecular weights: (a) linear, (b) ring, (c) linear[2]catenane, (d) trefoil knot, (e) linear[3]catenane, (f) cyclic[3]catenane, and (g) Borromean ring.}
  \label{fig:MDP_Twise_Scaled}
\end{figure}

\begin{figure}[t]
  \includegraphics[scale=1]{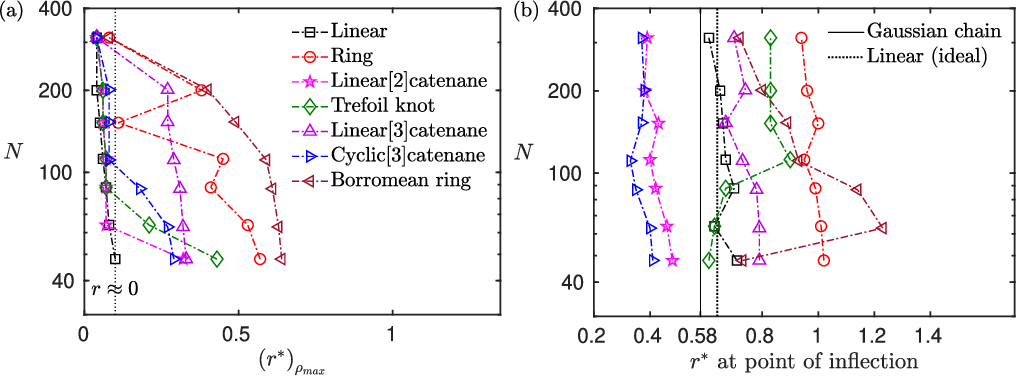}
\centering
  \caption{Variation of (a) radial location at maximum monomer density with molecular weight, and (b) radial location at point of inflection corresponding to maximum absolute value of negative slope of MDP with molecular weight. Legends in (b) are the same as in (a).}
 \label{fig:maxima}
\end{figure}

The monomer density profile (MDP), $\rho(r)$, provides a direct measure of the spatial distribution of the monomers around the center of mass within the macromolecule\cite{rauscher2020thermodynamics,guo2023theta} and is defined as follows,
\begin{equation}
    \rho(r) =
    \frac{
        \left\langle 
            \displaystyle \sum_{i=1}^{N} 
            \delta\left( r - \left| \mathbf{r}_{i} - \mathbf{r}_{\mathrm{cm}} \right| \right)
        \right\rangle
    }{
        4\pi r^{2}\,\Delta r
    }
\end{equation}
where $r_{cm}$ is the center of mass of the polymer chain. The monomer density profiles of the seven topologically distinct macromolecules are calculated at each molecular weight by averaging over five independent simulation runs. The resulting time and ensemble-averaged MDPs are presented in Figure \ref{fig:MDP_Twise}. The MDP curves of various polymers exhibit different shapes, as a consequence of the effects of their distinct intramolecular topology on the radial monomer distributions. The comparison of monomer density profiles of topologically distinct polymers at constant molecular weights is shown in Figure S2 in the Supplemental Material.
\begin{figure}[t]
  \includegraphics[scale=1]{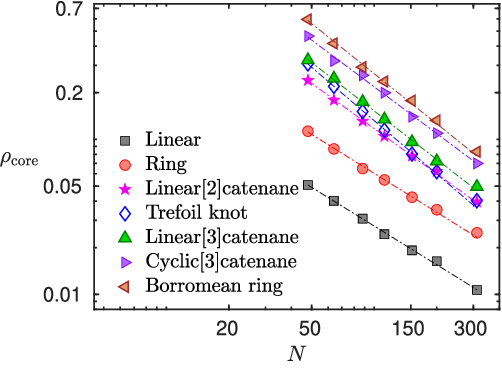}
\centering
  \caption{Variation of volume-averaged core density with molecular weight for the seven topologically distinct macromolecules.}
  \label{fig:core_density}
\end{figure}
The monomer density values decrease with increasing molecular weight across all seven topologically distinct macromolecules considered in the present work, as observed in Figure \ref{fig:MDP_Twise}, reflecting a relatively larger increase in the occupied volume ($\sim R_g^3$) of the macromolecule with increasing molecular weight. To further investigate this, we calculate the volume-averaged core density\cite{guo2023theta} ($\rho_{\mathrm{core}}$) as follows,
\begin{equation}
    \rho_{\mathrm{core}} = \left ( \frac{4}{3} \pi R_g^3  \right )^{-1} \int_{0}^{R_g} \rho (r) 4 \pi r^2 dr
\end{equation}
The variation of $\rho_{\mathrm{core}}$ with molecular weight for the seven topologically unique macromolecules is shown in Figure \ref{fig:core_density}. These variations are fitted well by a power law\cite{guo2023theta}, $\rho_{\mathrm{core}} \sim N^{\alpha}$, the values of the exponents ($\alpha$) for the seven topologically distinct polymers computed in the present work are given in the last column of Table \ref{tbl:exponent}. These exponent values range from $-0.83$ for the linear chain up to $-1.14$ for the trefoil knot. The average core density is analogous to the overlap concentration of the polymer, and scales as follows\cite{doi1986m,rubinstein2003polymer,guo2023theta},
\begin{equation}
\rho_{\mathrm{core}} \sim N / R_g^3
\end{equation}
By substituting $R_g \sim N^{\nu}$, we will get 
\begin{equation}
    \rho_{\mathrm{core}} \sim N^{1 - 3 \nu}
\end{equation}
The comparison of the computed exponent values of $\rho_{\mathrm{core}}$ vs. $N$, i.e., $\alpha$, with the reference values ($1 - 3 \nu$) is shown in Table \ref{tbl:exponent}. The computed values of the exponents are in good agreement with the reference values in each topologically distinct macromolecule, implying reasonably good scaling of the monomer density profiles with $N/R_g^3$. Hence, in order to check the similarity of the monomer density profiles across different molecular weights in each polymer case, we scale them by $N/R_g^3$ and define the corresponding normalized monomer density profile, $\rho^*(r^*)$, as follows,
\begin{equation}\label{eq:scaling}
    \rho^*(r^*) = \rho(r) / \left ( \frac{N}{R_g^3} \right )
\end{equation}
where $r^* = r/R_g$ is the scaled radial distance from the center of mass of the polymer. The normalized monomer density profiles of topologically distinct macromolecules are shown in Figure \ref{fig:MDP_Twise_Scaled}.
\begin{table}[t]
\centering
\caption{Comparison of exponent ($\alpha$) obtained from $\rho_{\mathrm{core}}$ vs $N$ with the reference value ($1 - 3\nu$). The values written within the brackets are $95 \%$ confidence intervals of the corresponding exponents.}
\begin{tabular}{lccc}
    Chain type & $\nu$ & $1 - 3 \nu$ & $\alpha$ \\
    \hline
    Linear & 0.62 (0.6, 0.64) & -0.86 (-0.92, -0.8) & -0.83 (-0.87, -0.8) \\
    Ring & 0.6 (0.6, 0.61) & -0.8 (-0.83, -0.8) & -0.84 (-0.89, -0.78) \\
    Linear[2]catenane & 0.64 (0.63, 0.66) & -0.92 (-0.98, -0.89) & -0.97 (-1, -0.94) \\
    Trefoil knot &  0.68 (0.66, 0.7) & -1.04 (-1.1, -0.98) & -1.14 (-1.18, -1.11) \\
    Linear[3]catenane & 0.67 (0.65, 0.69) & -1.01 (-1.07, -0.95) & -1.04 (-1.08, -1) \\
    Cyclic[3]catenane & 0.67 (0.65, 0.7) & -1.01 (-1.1, -0.95) & -1 (-1.11, -0.9) \\
    Borromean ring & 0.7 (0.68, 0.72) & -1.1 (-1.16, -1.04) & -1.07 (-1.16, -0.99) \\
    \hline
\end{tabular}
\label{tbl:exponent}
\end{table}
The successful collapse of the monomer density profiles across different molecular weights into a single curve (after a certain radial distance) in each topologically distinct case of the polymers under consideration is clearly visible in Figure \ref{fig:MDP_Twise_Scaled} and signifies the effectiveness of the proposed normalization. In the case of linear polymers, the MDPs are monotonically decreasing functions of radial distance for all the molecular weights under consideration. In the case of ring polymers, the monomer density profiles are depleted at $r^* \approx 0$ for relatively smaller molecular weights, which indicates that the closed ends of the ring polymers lead to a "hoop-like" structure whose center of mass lies in the interior with fewer monomers, and the excluded-volume interactions do not allow different segments of the closed loop to cross each other. As there is an increase in the molecular weight, the maxima gradually shifts from a non-zero radial distance to $r^* \approx 0$ (see Figure \ref{fig:MDP_Twise_Scaled}(b)), which reflects that the closed loop in the ring polymers folds into a self-avoiding three-dimensional conformations in which there are always some monomers very close to the center of mass, termed as "swollen-coil" type structure, making the monomer density profile a monotonically decreasing function of radial distance at $N=312$. Similar behavior is also observed in the case of linear[3]catenane (see Figure \ref{fig:MDP_Twise_Scaled}(e)), where at lower molecular weights, the excluded-volume interactions do not allow the multiple "hoop-like" structures of the constituent rings to cross each other, causing fewer monomers close to the center of mass, leading to the depletion in the MDPs at $r^* \approx 0$, whereas at higher molecular weight ($N=312$), the maxima of the MDP occurs at $r^* \approx 0$, thus transforming the catenated structure into "swollen-coil" type. In the cases of linear[2]catenane, trefoil knot, and cyclic[3]catenane, the transition of the MDPs from having depletion at the center of mass to being monotonically decreasing functions of radial distance occurs at relatively lower molecular weights in comparison to ring and linear[3]catenane, as shown in Figure \ref{fig:maxima}(a). This highlights the distinct role of intramolecular topology in governing the molecular-weight-dependent redistribution of monomers toward the central region of the macromolecules. At lower molecular weights, the Borromean ring exhibits the clearest depletion in MDP at $r^* \approx 0$, i.e., the monomer density is nearly zero at the central region (see Figure \ref{fig:MDP_Twise_Scaled}(g))  and then rises to a peak at a finite radial distance (for example, $(r)_{\rho_{max}} \approx 0.64 $ for $N=48$), indicating a hollow core, termed as "shell-like" structure, which can be attributed to the distinct interplay among the constituent rings of the Borromean ring led by the excluded-volume interactions. With increasing molecular weight of the Borromean ring, the shift of the maxima of the corresponding MDPs toward $r^* \approx 0$ occurs gradually and finally at $N=312$ the MDP of the Borromean ring becomes a monotonically decreasing function of radial distance, just like the other ring-type macromolecules under consideration. Thus, the structure of the Borromean ring exhibits a smooth transition with increasing molecular weight from being "shell-like" at lower molecular weight to gradually becoming a "swollen-coil" type at higher molecular weight. Moreover, the MDP of Borromean rings exhibits a shoulder at larger radial distance ($r^* \ge 1$) for lower molecular weights, indicating non-uniformity in the radial decay of the monomer density. However, this feature gradually disappears with increasing molecular weight. Taken together, the normalized MPDs of the seven topologically distinct macromolecules across various molecular weights convey that the polymers with intramolecular topological constraints undergo a molecular-weight-dependent redistribution of monomers toward the central region, whereas the linear chain exhibits significantly stronger self-similarity.

Furthermore, we calculate the slopes of the normalized monomer density profiles, and their variations with the scaled radial distance are shown in Figure S3 in the Supplemental Material. For linear and ring polymers, the absolute value of the negative slope of the MDPs initially increases with radial distance, reaching a maximum at the point of inflection, beyond which it gradually decreases, approaching zero at larger radial distances. This indicates that the spatial rate of decrease in monomer density for linear and ring polymers is non-uniform across the radial distances, transitioning smoothly from a sharp to a more gradual decrease with increasing radial position from the center of mass. This transition is marked by the point of inflection in the normalized monomer density profile of the corresponding macromolecule. Interestingly, the point of inflection of the ring polymers occurs at $r^* \approx 1$, i.e., close to the radius of gyration across the molecular weights under consideration (see Figure S3(b) in the Supplemental Material). The MDPs of five mechanically interlocked polymers exhibit multiple points of inflection throughout the radial distance from the center of mass at lower molecular weights (see Figure S3(c)-(g) in the Supplemental Material). However, the number of these inflection points reduces with increasing molecular weight, ending with only one point of inflection in the MDPs in each of the five mechanically interlocked macromolecules at $N \approx 200$ and 312 (see Figure S4(f) and (g)). The variation of points of inflection in the MDPs of the macromolecules with the molecular weight is shown in Figure \ref{fig:maxima}(b), where, in the case of multiple points, the point of inflection corresponding to the maximum absolute value of the negative slope is considered. In the case of linear, ring, linear[2]catenane, linear[3]catenane, and cyclic[3]catenane, the point of inflection remains largely unaffected by the molecular weight. In contrast, some dependency of the point of inflection on $N$ is observed in the case of the trefoil knot and Borromean ring. Notably, the points of inflection of the MDPs remain largely distinct from each other (except in a few cases where they overlap) in most of the topologically distinct macromolecules under consideration, even at higher $N$, unlike the point of maxima in MDPs, which collapses to $r^* \approx 0$ at higher molecular weights. Before proceeding further with the effect of mechanical interlocking on macromolecular conformations, we first analyze how the excluded-volume interactions influence the center of mass monomer distributions of linear and ring polymers by revisiting the monomer density profiles of the Gaussian chain and the ideal linear chain.

\subsection{Effect of excluded-volume interactions on distribution of monomers} \label{sec:EV}
\begin{figure}[t!]
  \includegraphics[scale=1]{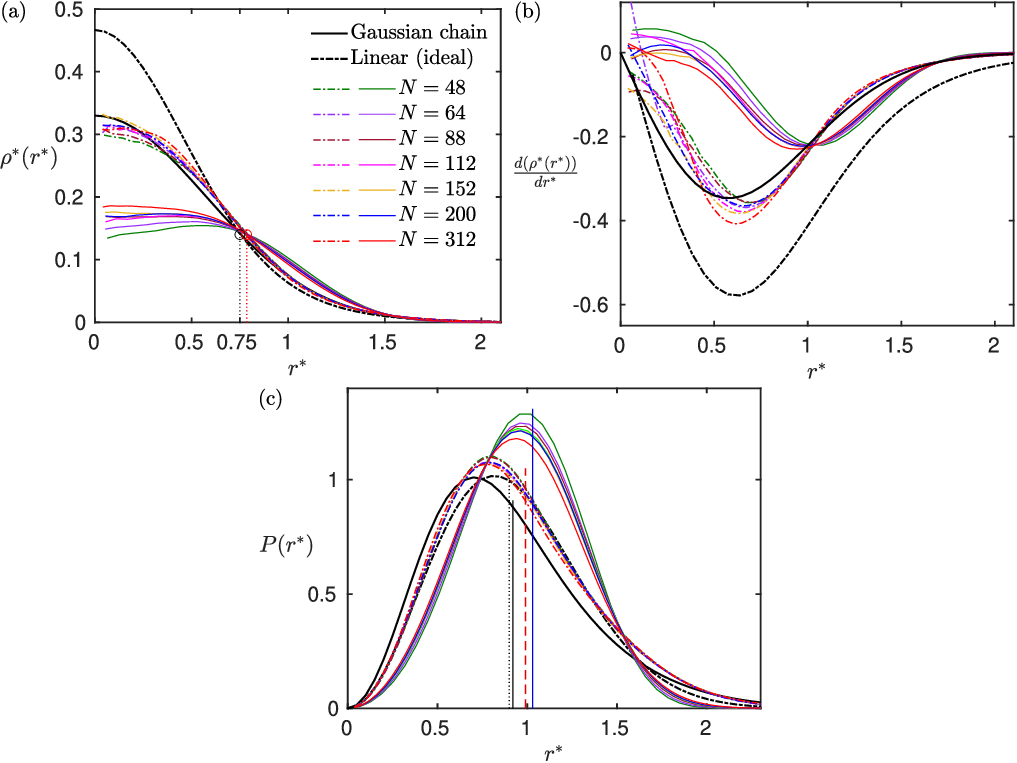}
\centering
  \caption{(a) Normalized monomer density profiles, (b) slopes of the normalized monomer density profiles, and (c) radial probability distribution. Legends in (b) and (c) are the same as in (a), dashed lines (colored) represent self-avoiding linear polymers, continuous lines (colored) represent self-avoiding ring polymers, vertical dotted lines in (a) represent the point of intersection of monomer density profiles of linear and ring: the black dotted line is for ideal polymers, while the red dotted line is for self-avoiding polymers, the vertical lines in (c) represent the mean radial position of the radial probability distribution: the dotted black line is for the ideal linear chain, the continuous black line is for the Gaussian chain, the dashed red line is for self-avoiding linear polymers, and the continuous blue line is for self-avoiding ring polymers.}
 \label{fig:gauss}
\end{figure}

For a Gaussian polymer chain, the monomers obey the Gaussian distribution\cite{doi1986m,rubinstein2003polymer,wang201750th} and the corresponding monomer density profile, $\rho_{\mathrm{Gauss}}(r)$, can be expressed as follows,
\begin{equation}
\rho_{\mathrm{Gauss}}(r)
=
\frac{N}{R_g^3}
\left(\frac{3}{2\pi}\right)^{3/2}
\exp\left(-\frac{3r^2}{2R_g^2}\right)
\label{eq:ideal_ring_mdp}
\end{equation}
After scaling $\rho_{\mathrm{Gauss}}(r)$ as per equation (\ref{eq:scaling}), we get the normalized monomer density profile of the Gaussian chain, $\rho^*_{\mathrm{Gauss}}(r^*)$, as follows,
\begin{equation}
\rho_{\mathrm{Gauss}}^*(r^*)
=
\left(\frac{3}{2\pi}\right)^{3/2}
\exp\left(-\frac{3 {r^*}^2}{2}\right)
\label{eq:ideal_ring_mdp}
\end{equation}
The ideal ring polymer has Gaussian-distributed monomer distributions\cite{zimm1949dimensions,tsolou2010melt,rauscher2020thermodynamics}, implying that the Gaussian chain approximation for the monomer density profile is applicable for an ideal ring polymer. However, the monomer density profile of an ideal linear chain is not identical to the Gaussian chain, due to the chain end effects, and instead is expressed as follows\cite{isihara1950probable,debye1952distribution,yamakawa1971modern,cohen2007trapping,wang201750th},
\begin{equation}
\rho_{\mathrm{ideal,linear}}(r)=N\int_0^1 d\epsilon
\left[
\frac{9}{2\pi N \sigma_p^2
\left(3\epsilon^2-3\epsilon+1\right)}
\right]^{3/2}
\exp\left[
-\frac{9r^2}{
2N \sigma_p^2\left(3\epsilon^2-3\epsilon+1\right)}
\right].
\label{eq:wang230}
\end{equation}
where $\epsilon$ ($0 \le \epsilon \le 1$) is used to represent contour position. By normalizing the density as per equation (\ref{eq:scaling}) and substituting $R_{g}^2 = N \sigma_p^2 / 6$ (mean-square radius of gyration value of an ideal linear chain\cite{rubinstein2003polymer,wang201750th}), we get the normalized monomer density profile of the ideal linear chain as follows,
\begin{equation}
\rho_{\mathrm{ideal,linear}}^*(r^*)=
\int_0^1 d\epsilon
\left[
\frac{3}{
4\pi\left(3\epsilon^2-3\epsilon+1\right)}
\right]^{3/2}
\exp\left[
-\frac{3{r^*}^2}{
4\left(3\epsilon^2-3\epsilon+1\right)}
\right].
\label{eq:wang_scaled}
\end{equation}
The normalized monomer density profiles for the Gaussian chain and the ideal linear chain, plotted using equations (\ref{eq:ideal_ring_mdp}) and (\ref{eq:wang_scaled}), respectively, are shown in Figure \ref{fig:gauss}(a) along with the results of self-avoiding linear and ring polymers from the present simulations, which are replotted for comparison. Interestingly, the normalized monomer density profiles of the self-avoiding linear chains are found to be relatively closer to the Gaussian chain than the ideal linear chain profile. The normalized monomer density values of self-avoiding linear polymers are appreciably higher than those of the ring polymers at lower radial distances. With an increase in radial position from the center of mass, the normalized density profiles of self-avoiding linear and ring polymers gradually become close to each other, eventually intersecting at $r^* \approx 0.78$, and after which there are no significant differences in their normalized density values.
Thus, the point of intersection of MDPs of self-avoiding linear and ring polymers provides a reference to divide the normalized MDP curves into two regimes: an inner radial region ($r^* < 0.78$), where the normalized monomer density values of the two topologies are appreciably different from each other, and an outer radial region ($r^* > 0.78$), where the corresponding normalized density values are relatively close. These two regions are also observed in the comparison of normalized MDPs of the ideal linear and ideal ring (represented by the Gaussian chain), where the intersection of the corresponding MDPs happens at $r^* \approx 0.75$, which is notably close to that of their self-avoiding counterpart. These findings highlight the efficacy of ideal-chain models in capturing certain important features of the equilibrium conformations of the self-avoiding linear and ring polymers. Furthermore, we calculate the slopes of the normalized monomer density profiles, where the points of inflections are clearly visible, shown in Figure \ref{fig:gauss}(b). The points of inflection of the normalized density profiles of the self-avoiding linear polymers occur at $r^* \approx 0.66$, which is notably close to that of the ideal linear chain ($r^* = 0.64$). In contrast, for the case of the self-avoiding ring polymers, the points of inflection of the normalized density profiles occur at $r^* \approx 1$, which is far from that of the ideal ring polymer ($r^* = 0.58$), represented by the Gaussian chain.

To analyze further, we calculate the corresponding radial probability distribution (RPD), $P(r^*)$, as follows\cite{wang201750th},
\begin{equation}\label{eqn:rpd}
    P(r^*) = 4 \pi r^{*2} \rho^*(r^*)
\end{equation}
RPD represents the probability density of finding a monomer within a spherical shell between $r^*$ and $r^* + dr^*$ from the center of mass of the macromolecule and is used to calculate the statistical moments of the monomer radial positions. The plots of RPD of the Gaussian chain, ideal linear chain, and self-avoiding linear and ring polymers are shown in Figure \ref{fig:gauss}(c). The comparative plot of the radial probability distributions for the ideal linear chain and the Gaussian chain has also been shown by \citet{wang201750th}. The shape of the RPD is analyzed using the following quantities: non-Gaussian parameter ($\delta$), coefficient of variation (CoV), skewness ($\gamma$), and Pearson kurtosis ($\beta$), calculated as follows,
\begin{equation}\label{eqn:nongauss}
    \delta =
    \frac{3\langle r^{*4}\rangle}
    {5\langle r^{*2}\rangle^2}-1
\end{equation}
\begin{equation}\label{eqn:CoV}
    \mathrm{CoV} = \frac{s}{\mu}
\end{equation}
\begin{equation}\label{eqn:skew}
    \gamma =
    \frac{\left\langle (r^*-\mu)^3\right\rangle}{s^3}
\end{equation}
\begin{equation}\label{eqn:kurt}
    \beta =
    \frac{\left\langle (r^*-\mu)^4\right\rangle}{s^4}
\end{equation}
where mean ($\mu$), variance ($s^2$), standard deviations ($s$), and the other moments are calculated as follows,
\begin{equation}
    \mu = \langle r^* \rangle = \int_0^\infty r^* P(r^*),dr^*
\end{equation}
\begin{equation}
    s^2 = \int_0^\infty (r^* - \mu)^2 P(r^*),dr^*
\end{equation}
\begin{equation}
    \langle r^{*n}\rangle =
    \int_0^\infty r^{*n}P(r^*)\,dr^*
\end{equation}
\begin{equation}
    \left\langle (r^*-\mu)^n\right\rangle = \int_0^\infty (r^* - \mu)^n P(r^*),dr^*
\end{equation}
\begin{table}[t]
\centering
\caption{Ideal chain vs. self-avoiding chains comparison: non-Gaussian parameter ($\delta$), coefficient of variation (CoV), skewness ($\gamma$), and Pearson kurtosis ($\beta$).}
\begin{tabular}{ccccc}
Parameters & Gaussian chain & Ideal linear & Self-avoiding linear & Self-avoiding ring \\
\hline
$\delta$ & 0 & 0.2 & $-0.01 \pm 0.005$ &  $-0.21 \pm 0.02$\\
CoV (in $\%$) & 42.2 & 46.74 & $42.93 \pm 0.22$ & $33.96 \pm 0.96$ \\
$\gamma$ & 0.49 & 0.89 &  $0.2 \pm 0.02$ & $-0.46 \pm 0.13$ \\
$\beta$ & 3.11 & 4.06 & $2.68 \pm 0.06$ & $2.5 \pm 0.03$ \\
\hline
\end{tabular}
\label{tbl:shapedesc}
\end{table}
The calculated values of $\delta$, CoV, $\gamma$, and $\beta$ for Gaussian chain, ideal linear chain, and self-avoiding linear and ring polymers have been summarized in Table \ref{tbl:shapedesc}. The non-Gaussian parameter (equation (\ref{eqn:nongauss})) quantifies the deviation of the RPD of a polymer chain from the Gaussian fourth-moment relation. Its value is 0.2 for an ideal linear chain \cite{wang201750th}, whereas it is zero for an ideal ring polymer represented by the Gaussian chain statistics. For self-avoiding linear polymers, $\delta$ is found to be approximately -0.01 in the present simulation, indicating a radial probability distribution very close to that of the Gaussian chain statistics. In contrast, for self-avoiding ring polymers, $\delta$ is computed to be approximately -0.21 in the present simulation, implying a larger deviation from the Gaussian chain statistics. These results suggest that excluded-volume interactions affect the distribution of monomers in linear and ring polymers in contrasting ways. In the former, excluded-volume interactions bring the distribution of the monomers closer to that of the Gaussian chain statistics, whereas in the latter, they push it further away from the same. Thus, the effect of excluded-volume interactions on the radial probability distribution of macromolecules is highly sensitive to the intramolecular topology.

The coefficient of variation (equation (\ref{eqn:CoV})) quantifies the relative radial dispersion of monomers with respect to their mean radial distance, providing a scale-independent measure of the spread of the monomer distribution. The CoV values are summarized in the second row of Table \ref{tbl:shapedesc}. The coefficients of variation of the radial probability distribution of self-avoiding ring polymers ($\approx 33.96\%$) are found to be lower than those of self-avoiding linear polymers ($\approx 42.93\%$) in the present simulation, consistent with the corresponding trend observed for their ideal counterparts. Specifically, the CoV of an ideal ring polymer ($42.2\%$), represented by the Gaussian chain statistics, is lower than that of an ideal linear chain ($46.74\%$). These consistent trends for both ideal and self-avoiding polymers of linear and ring type imply that the closure of the two ends of a linear chain reduces the radial dispersion of monomers with respect to the mean radial distance. This underscores the influence of ring closure, the simplest form of intramolecular topological constraints, in governing the equilibrium conformational characteristics of macromolecules.

Skewness (equation (\ref{eqn:skew})) quantifies the degree and direction of asymmetry of the radial probability distribution of monomers with respect to the mean radial distance. A symmetric distribution has zero skewness, whereas positive and negative skewness represent relatively extended tails towards larger and smaller radial distances, respectively. The skewness values are summarized in the third row of Table \ref{tbl:shapedesc}. The radial probability distributions of the Gaussian chain, ideal linear chains, and self-avoiding linear chains are positively skewed, whereas those of the self-avoiding ring polymers are found to be exhibiting negative skewness, as indicated by the signs of their respective values of $\gamma$. The RPD of the Gaussian chain shows a skewness of approximately 0.49, equivalent to that of the Maxwellian distribution. The ideal linear chain, with a skewness of approximately 0.89, exhibits a larger degree of asymmetry in its radial probability distribution compared to the Gaussian chain statistics. In contrast, the skewness of self-avoiding linear chains is found to be approximately 0.2 in the present simulation, indicating a considerably lower degree of asymmetry in the distribution of monomers than that of the ideal linear chain. This suggests that excluded-volume interactions make the radial distribution of monomers in linear polymers appreciably less asymmetric without changing the direction of skewness. For self-avoiding ring polymers, the skewness is computed to be approximately $-0.46$ in the present simulation, whereas for the ideal ring polymer represented by the Gaussian chain statistics, the skewness is 0.49. This indicates that excluded-volume interactions reverse the direction of asymmetry in the radial probability distribution of ring polymers, changing it from positively skewed to negatively skewed without making any appreciable modifications to the degree of asymmetry. These results for linear and ring polymers highlight the sensitivity of the effect of the excluded-volume interactions on the equilibrium conformations of the macromolecules to their intramolecular topology.

Pearson kurtosis (equation (\ref{eqn:kurt})) characterizes the relative contribution of monomers located at extreme deviations from the mean radial distance to the fourth central moment of the radial probability distribution, and thus quantifies its tailedness. For the normal distribution, $\beta = 3$, termed as mesokurtic, whereas $\beta < 3$ and $\beta > 3$, labeled as platykurtic and leptokurtic, respectively. While a platykurtic distribution is characterized by relatively thinner tails than the normal distribution, a leptokurtic distribution represents comparatively heavier tails than the same. The $\beta$ values are shown in the fourth row of Table \ref{tbl:shapedesc}. The kurtosis values of the Gaussian chain and the ideal linear chain are greater than 3, and thus have leptokurtic radial probability distributions. In contrast, the self-avoiding linear and ring polymers have platykurtic radial probability distributions. The Gaussian chain exhibits a kurtosis of approximately 3.12, corresponding to that of the Maxwellian distribution. This value, slightly higher than 3, indicates a modest enhancement in the fourth central moment relative to the normal distribution. For the ideal linear chain, the $\beta$ is approximately 4.06, which is reasonably higher than that of the Gaussian chain statistics, indicating relatively greater contributions from monomers at extreme deviations from the mean radial distance to the fourth central moment of the RPD. The kurtosis values for self-avoiding linear and ring polymers are computed to be approximately 2.68 and 2.5 in the present simulation, respectively. These values are considerably lower than those of their corresponding ideal counterparts, indicating that excluded-volume interactions suppress the relative contributions of monomers at extreme deviations from the mean radial distance to the fourth central moment of the radial probability distributions, and transform the corresponding monomer distributions from leptokurtic to platykurtic. Interestingly, the kurtosis values of self-avoiding linear and ring polymers are very similar, suggesting analogous fourth-moment characteristics of the corresponding RPD despite their different intramolecular topologies.

\subsection{Effect of mechanical interlocking on distribution of monomers}
\begin{figure}
  \includegraphics[scale=1]{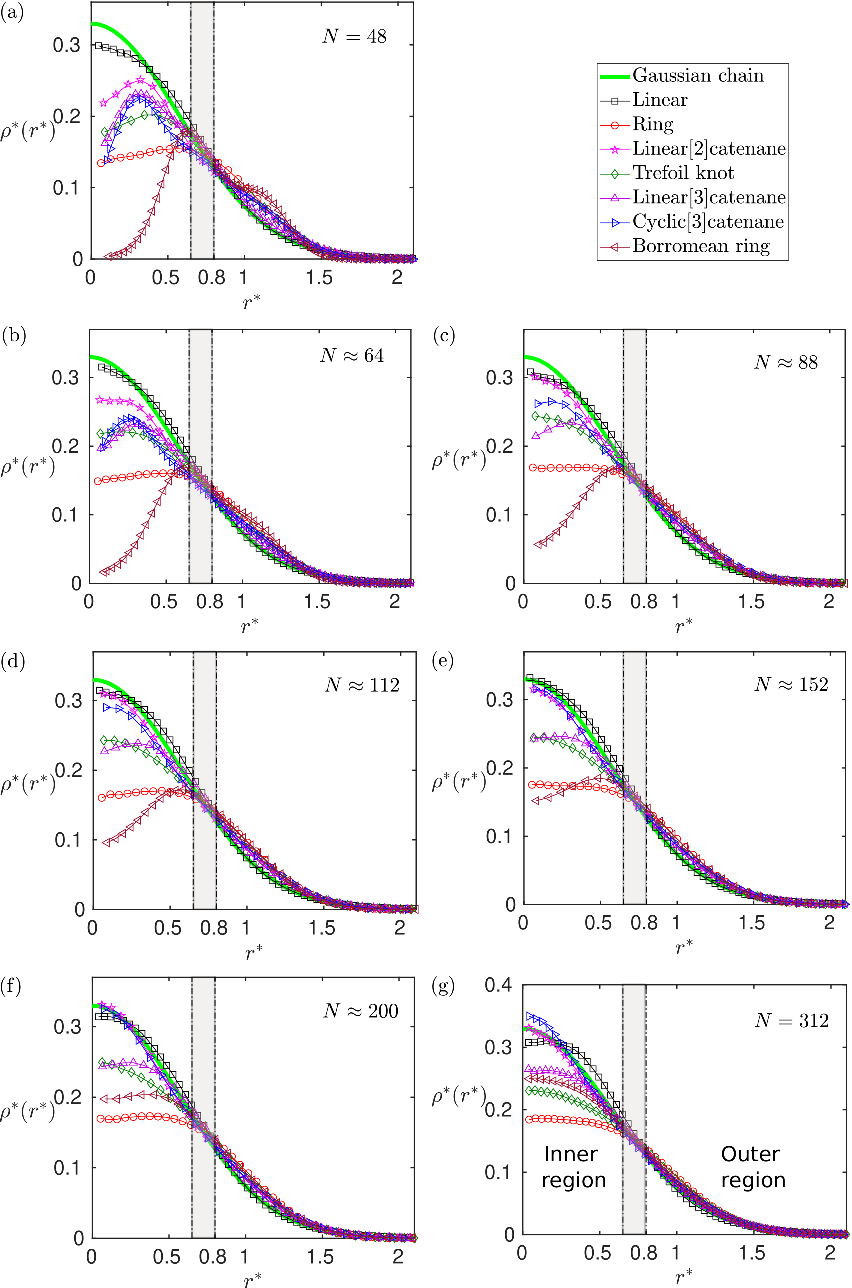}
\centering
  \caption{Normalized monomer density profiles of topologically distinct macromolecules at constant molecular weights: (a) $N=48$, (b) $N \simeq 64$, (c) $N \simeq 88$, (d) $N \simeq 112$, (e) $N \simeq 152$, (f) $N \simeq 200$, and (g) $N = 312$.}
  \label{fig:MDP_Nwise}
\end{figure}
The comparison plots of normalized monomer density profiles for topologically distinct polymers at constant molecular weights are shown in Figure \ref{fig:MDP_Nwise}, where the effect of intramolecular topology on radial monomer distributions is clearly visible from the distinctive shapes of the corresponding normalized MDP curves. Interestingly, the scaled monomer density profiles of linear[2]catenane and cyclic[3]catenane almost coincide with each other for $N=152$ and $N=200$ (see Figure \ref{fig:MDP_Nwise}(e) and (f)), and remain very close to each other at $N=112$ and $N=312$ (see Figure \ref{fig:MDP_Nwise}(d) and (g)). At smaller radial distances from the center of mass, linear[2]catenane, trefoil knot, linear[3]catenane, and cyclic[3]catenane have higher normalized monomer density than the ring polymer (red markers in Figure \ref{fig:MDP_Nwise}) at all molecular weights under consideration. As we move away from the center of mass, after a certain radial distance, the normalized monomer densities of these four mechanically interlocked macromolecules gradually decrease, and the corresponding normalized MDP curves eventually intersect with those of the ring polymers at $r^*$ in the range $0.65-0.8$ for the various molecular weights under consideration. After the intersection, the normalized monomer densities of these four mechanically interlocked macromolecules remain close to those of the ring polymers at larger radial distances from the center of mass. Thus, by considering the range of intersection points of MDPs of the mechanically interlocked macromolecules with that of the ring polymer as a reference, we can divide the radial positions from the center of mass of the macromolecules into two regimes (see Figure \ref{fig:MDP_Nwise}(g)): the inner radial region, where the effect of mechanical interlocking on the radial monomer distributions is significant, and the outer radial region, where it doesn't have any appreciable effect. In the inner radial region, the normalized monomer density of the Borromean ring exhibits a transition from being lower than that of the ring polymer at smaller molecular weights ($N \approx 48,64,88$ and $112$) to being close at intermediate molecular weight ($N \approx 152$), and finally becoming relatively higher at larger molecular weights ($N \approx 200$ and $312$). However, in the outer radial region, the normalized MDP of the Borromean ring remains close to that of the ring polymer across all molecular weights. Further, at large molecular weights ($N \approx 200$ and $312$), the intersection point of the normalized monomer density profiles of the Borromean ring and the ring polymer falls in the range $0.65-0.8$, similar to those of the other four mechanically interlocked macromolecules (see Figure \ref{fig:MDP_Nwise}(f) and (g)). Notably, the intersection point of the linear and ring polymers ($r^* \approx 0.78$), which has also been discussed earlier in section \ref{sec:EV}, falls in the same range. These findings suggest that the spectrum of the normalized monomer density profiles of the seven topologically distinct macromolecules considered in the present work can be divided into the inner radial region and outer radial region, such that the intramolecular topology has a substantial effect on the radial monomer distributions in the inner region, while its effect is considerably less pronounced in the outer radial region. The explicit effect of the intramolecular topology on the radial monomer distributions is not readily discernible from the comparison of the unscaled monomer density profiles of the macromolecules at constant molecular weight (see Figure S2 in the Supplemental Material) owing to the differences in their respective spatial extents as discussed in section \ref{sec:RoG}. Upon scaling them appropriately (as per equation (\ref{eq:scaling})), the size dependency of the density profiles has been eliminated as shown in section \ref{sec:MDP}. Consequently, the normalized monomer density profiles enable the delineation of the explicit effect of the intramolecular topology on the radial monomer distributions of the macromolecules. Hence, the normalized monomer density profile emerges as a pertinent parameter for studying the conformational characteristics of macromolecules with diverse intramolecular topologies.
\begin{figure}
  \includegraphics[scale=1]{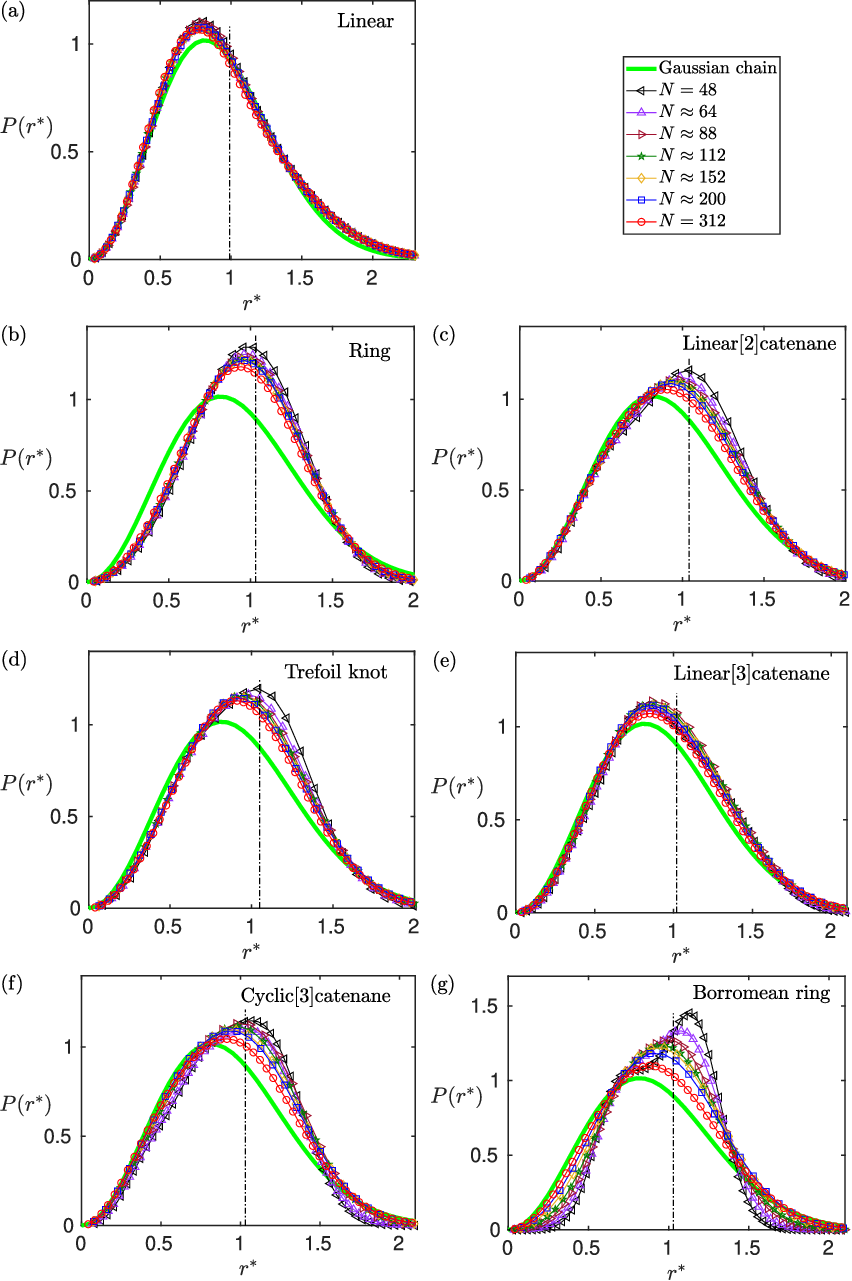}
\centering
  \caption{Radial probability distribution: (a) linear, (b) ring, (c) linear[2]catenane, (d) trefoil knot, (e) linear[3]catenane, (f) cyclic[3]catenane, and (g) Borromean ring. The dashed vertical lines in each plot represent the approximate radial mean position.}
  \label{fig:RPD_Twise}
\end{figure}

\begin{figure}[t]
  \includegraphics[scale=1]{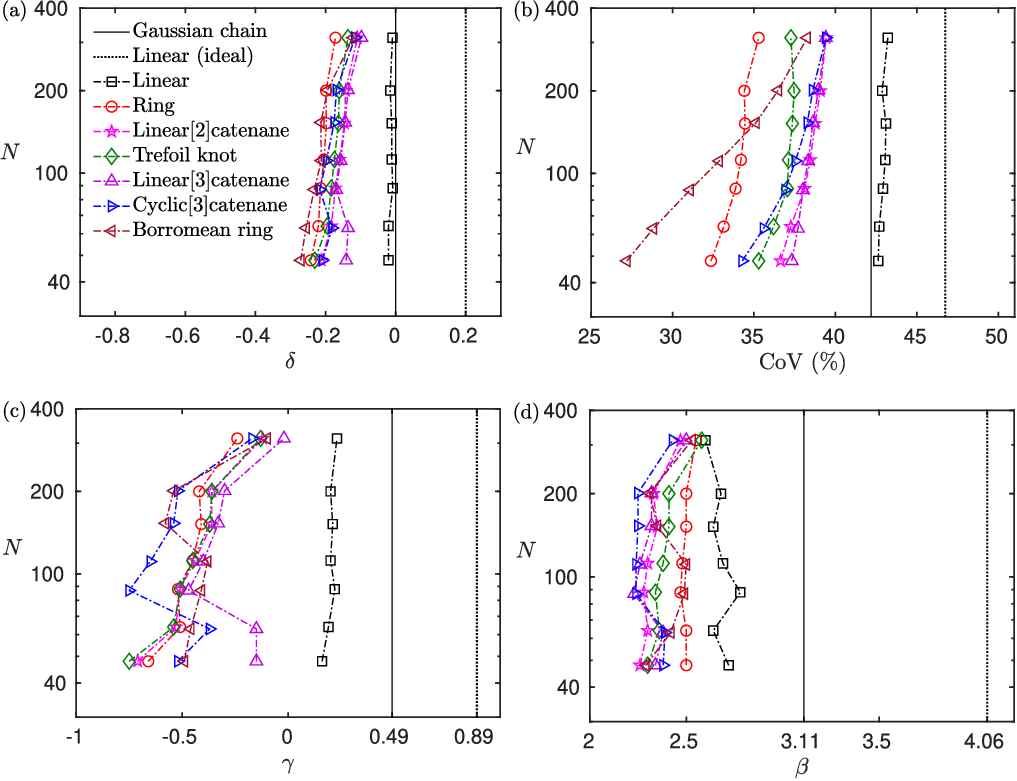}
\centering
  \caption{Variation of (a) non-Gaussian parameter, (b) coefficient of variation, (c) skewness, and (d) Pearson kurtosis of radial probability distribution of seven topologically distinct macromolecules with molecular weight, along with those of Gaussian chain and ideal linear chain for reference. Legends in (b), (c), and (d) are the same as in (a).}
 \label{fig:kurto}
\end{figure}

To analyze further, we calculate the radial probability distributions (using equation (\ref{eqn:rpd})) of the seven topologically distinct polymers at various molecular weights, which are shown in Figure \ref{fig:RPD_Twise}. The comparison plots of RPDs of the topologically distinct macromolecules at constant molecular weight are shown in Figure S5 in the Supplemental material. The corresponding values of non-Gaussian parameters, coefficients of variation, skewness, and Pearson kurtosis are shown in Figure \ref{fig:kurto}, whereas the corresponding values of the mean and standard deviation are shown in Figure S6 in the Supplemental Material.

The non-Gaussian parameters, $\delta$, are shown in Figure \ref{fig:kurto}(a) and found to be $-0.16 \pm 0.03$ (linear[2]catenane), $-0.18 \pm 0.03$ (trefoil knot), $-0.14 \pm 0.02$ (linear[3]catenane), $-0.18 \pm 0.03$ (cyclic[3]catenane), and $-0.21 \pm 0.05$ (Borromean ring) across the range of molecular weights considered in this work. These values are comparable to the $\delta$ values of ring polymers ($-0.21 \pm 0.02$). The magnitudes of $\delta$ of linear[2]catenane and linear[3]catenane are lower than those of the ring polymers at all molecular weights. Trefoil knot is found to have slightly lower magnitudes of $\delta$ than those of the ring polymers in the majority of the molecular weight cases, except at $N=48$, where it is approximately equal. Similarly, cyclic[3]catenane has shown slightly lower magnitudes of $\delta$ than those of the ring polymers in the majority of the molecular weight cases. However, in a few cases ($N \approx 88$ and $112$), it has $\delta$ values approximately equal to ring polymers. The magnitudes of $\delta$ of Borromean rings are higher than those of ring polymers at low molecular weights ($N \approx$ 48 and 64), approximately equal at intermediate molecular weights ($N \approx$ 88, 112, 152, and 200), and relatively lower at $N=312$, as shown in Figure \ref{fig:kurto}(a). Collectively, these results convey that although the effect of mechanical interlocking on the non-Gaussian parameters of the RPD of the macromolecules is sensitive to the molecular weight, in a majority of cases considered in the present work, the non-Gaussian parameters of mechanically interlocked macromolecules are found to deviate relatively less from the Gaussian chain statistics than the extents of deviation of the ring polymers.

The CoV (in $\%$) of the four mechanically interlocked polymers (see Figure \ref{fig:kurto}(b)) are found to be $38.24 \pm 1$ (linear[2]catenane), $36.82 \pm 0.79$ (trefoil knot), $38.34 \pm 0.73$ (linear[3]catenane), and $37.23 \pm 1.8$ (cyclic[3]catenane), with a mild monotonic increase in the values with increasing molecular weight. On the other hand, in the case of the Borromean ring, there is a relatively faster monotonic increase in CoV with increasing molecular weight from $27.19 \%$ ($N=48$) to $38.26 \%$ ($N=312$). The CoV of linear[2]catenane, trefoil knot, linear[3]catenane, and cyclic[3]catenane are higher than those of ring polymers throughout all molecular weights, implying relatively larger radial dispersion of the monomers with respect to the mean radial position in these four mechanically interlocked macromolecules than that of the ring polymers. The CoV of the Borromean ring undergoes a transition from being lower than that of the ring polymer at low molecular weights to being relatively higher at large molecular weights, suggesting a gradual transformation in the distribution of monomers of the Borromean ring from being less dispersive than the ring polymer at low molecular weights to being relatively more dispersive at large molecular weights. Taken together, these results indicate that the presence of mechanical bonds generally leads to greater dispersion of monomers around the radial mean in comparison to ring polymers, although the extent of dispersion depends on the considered molecular weight range.

The variation in skewness of the radial probability distributions of the polymers under consideration with $N$ is shown in Figure \ref{fig:kurto}(c). Except for the linear chain, all six topologically distinct macromolecules have negative skewness across the range of molecular weights considered in this work. The skewness magnitude of linear[2]catenane and trefoil knot is slightly higher than that of the ring polymer at low molecular weight ($N=48$), becomes approximately equal at intermediate molecular weights ($N=64,88$, and $112$), and gradually reduces to lower values at higher molecular weights ($N=152,200$, and $312$). This trend indicates a systematic transformation in their radial monomer distributions from being more asymmetric than that of ring polymers at low molecular weights to being relatively less asymmetric at high molecular weights. Linear[3]catenane exhibits a lower degree of skewness than that of the ring polymer across all molecular weights, indicating a relatively less asymmetric radial monomer distribution. Interestingly, at $N=312$, the linear[3]catenane has $\gamma = -0.02$, which is very close to 0, implying a near symmetrical RPD. The skewness magnitude of cyclic[3]catenane is lower than that of the ring polymer at $N \approx 48, 64$ and $312$, while being relatively higher at $N \approx 88, 112, 152$ and $200$. In a similar fashion, the skewness magnitude of the Borromean ring is lower than that of the ring polymer at $N \approx 48, 64, 88, 112$ and $312$, whereas it is relatively higher at $N \approx 152$ and $200$. All five mechanically interlocked polymers have a lower degree of skewness than the ring polymers at $N=312$, indicating relatively less asymmetric RPD at higher molecular weight.

The kurtosis values of the radial probability distributions of the topologically distinct polymers across the range of molecular weights considered in this work are shown in Figure \ref{fig:kurto}(d). All mechanically interlocked macromolecules have kurtosis less than 3 at all molecular weights, suggesting that their corresponding radial probability distributions are platykurtic. At $N=312$, the kurtosis of all five mechanically interlocked polymers is relatively closer to that of the ring polymer in comparison to $N=48$, which is also visible by the closeness of the tails of the corresponding radial probability distributions at $N=312$ in comparison to $N=48$ (see Figure S5(a) and (g) in the Supplemental Material). Linear[2]catenane, linear[3]catenane, and cyclic[3]catenane have lower kurtosis than that of the ring polymer throughout all molecular weights. The kurtosis of the trefoil knot remains smaller than that of the ring polymers at all molecular weights except at $N=312$, where it becomes approximately equal. The kurtosis of the Borromean ring is very close to that of the ring polymer at $N \approx 88,112$ and 312, whereas it is relatively smaller at other molecular weights. Altogether, these results convey that the kurtosis of the radial probability distribution of the mechanically interlocked polymers is lower than that of ring polymers in the majority of the molecular weight cases, while the relative differences are sensitive to the molecular weight. Thus, the presence of mechanical interlocking generally reduces the contributions of monomers located at extreme deviations from the radial mean to the fourth-central moment of the corresponding radial probability distribution of the polymers. 

\section{Conclusions}
In the present work, we have investigated the conformational characteristics of seven topologically distinct macromolecules at equilibrium under good solvent conditions using the hybrid MD-MPCD simulation. In particular, we have explored the effect of mechanical interlocking on the spatial extent and the radial monomer distributions of the polymers in the limit of infinite dilution. We have shown that the mean-square radius of gyration of mechanically interlocked macromolecules is reduced by approximately 60 – $70\%$ for linear[2]catenane, trefoil knot, and linear[3]catenane, and by 70 – $80\%$ for cyclic[3]catenane and Borromean ring, compared with that of linear polymers of similar molecular weights. Notably, the geometrical shrinking factor of mechanically interlocked macromolecules exhibits a molecular-weight dependence, unlike that of ring polymers, for which it remains approximately constant across the range of molecular weights under consideration.

Furthermore, we have studied the effect of intramolecular topology on the spatial distributions of monomers around the center of mass of macromolecules by calculating their monomer density profiles. We have shown that the volume-averaged core density of the seven topologically distinct macromolecules under consideration exhibits a power-law dependence on molecular weight, with the corresponding scaling exponents approximately equal to $1-3\nu$, where $\nu$ is the exponent governing the power-law variation of $R_g$ with $N$. Accordingly, by normalizing the MDPs with $N/R_g^3$, we define normalized monomer density profiles that allow us to examine the conformational characteristics of different topologies across various molecular weights. Consequently, the normalized MDPs exhibit a collapse beyond a certain radial distance across different molecular weights within each topologically distinct macromolecule, substantiating the effectiveness of the proposed scaling. The normalized MDPs further reveal that macromolecules with intramolecular topological constraints exhibit a molecular-weight-dependent redistribution of monomers toward the center of mass, while linear chains display a substantially stronger degree of self-similarity across the molecular weights under consideration. Consistent with this observation, the maxima of the normalized MDPs for macromolecules with intramolecular topological constraints gradually shift from non-zero radial distances toward $r^* \approx 0$ with increasing molecular weight, while the locations of their points of inflection remain largely unaffected. Interestingly, the point of inflection of the MDP of ring polymers occurs approximately at a radial position close to their radius of gyration.

We have also investigated the effect of excluded-volume interactions on macromolecular conformations by comparing the normalized MDPs and the corresponding radial probability distributions of self-avoiding linear and ring polymers (computed from the present simulation) with those of the ideal linear chain and the Gaussian-chain reference representing the ideal ring polymer. Excluded-volume interactions are found to influence the equilibrium conformations of linear and ring polymers in contrasting ways: they bring the monomer distributions of linear chains closer to the Gaussian chain statistics, whereas they drive the monomer distributions of ring polymers away from the same. Furthermore, the excluded-volume interactions invert the direction of asymmetry in the radial probability distribution of ring polymers, whereas in linear polymers they make the radial probability distribution less asymmetric, without changing the direction of skewness. Further, we have shown that excluded-volume interactions transform the RPDs of both linear and ring polymers from leptokurtic in the ideal case to platykurtic in the self-avoiding case, as quantified by their respective Pearson kurtosis values.

Furthermore, we have shown that the normalized monomer density profiles of the five mechanically interlocked macromolecules intersect those of ring polymers in the radial distance range $0.65-0.8$ times $R_g$, consequently, by taking this range as a reference, we divide the radial positions from the center of mass of the macromolecules into two regimes: the inner radial region and the outer radial region. We have shown that while mechanical interlocking affects the radial distribution of monomers in the inner region, it doesn't exhibit any substantial effect in the outer region. Thus, the normalized monomer density profile has been proven to be an important parameter in the conformational analysis of macromolecules in dilute solutions.

We have also calculated the radial probability distributions from the normalized monomer density of the seven topologically distinct macromolecules across a range of molecular weights and evaluated the corresponding statistical moments. The RPDs of mechanically interlocked polymers exhibit comparatively smaller deviations from Gaussian-chain statistics than those of ring polymers in most cases, as quantified by the corresponding non-Gaussian parameters. Moreover, mechanical interlocking generally results in greater radial dispersion of monomers around the radial mean compared with ring polymers, as quantified by the coefficients of variation of the corresponding RPDs. The radial probability distributions of the six macromolecules with intramolecular topological constraints exhibit negative skewness, while the RPDs of linear polymers are positively skewed at all molecular weights. Finally, we have shown that mechanical interlocking generally reduces the Pearson kurtosis of the corresponding RPDs, indicating a diminished relative contribution from monomers located at extreme deviations from the radial mean to the fourth-central moment of the corresponding radial probability distribution of the polymers.

We anticipate that the normalized monomer density profile introduced in the present work could potentially be useful in elucidating other complex conformational phenomena in polymeric systems, such as the coil-to-globule transition in polyzwitterions\cite{das2026temperature} and sequence-dependent compaction in active–passive copolymers\cite{jangir2026hydrodynamic}. The conformational characteristics of mechanically interlocked macromolecules elucidated in the present work may provide useful insights into the design of advanced materials for engineering applications involving mechanically interlocked polymers\cite{wang2026progress}. Moreover, these findings could contribute to further understanding of biological systems in which topological constraints play a major role, such as the conformational dynamics of knotted DNA\cite{arsuaga2005dna,kumar2019complex}.

\begin{acknowledgement}

G.T. gratefully acknowledges partial support from the National Supercomputing Mission, Department of Science and Technology, India, in the form of computing time provided on the PARAM Pravega high-performance computing system housed at the Supercomputing Education and Research Centre, Indian Institute of Science.

\end{acknowledgement}

\begin{suppinfo}
Supporting Information is available: MPCD simulation snapshots (Figure S1); monomer density profiles of topologically distinct macromolecules at constant
molecular weights (Figure S2); slopes of normalized monomer density profiles of topologically distinct macromolecules at various molecular weights (Figure S3); slopes of normalized monomer density profiles of topologically distinct macromolecules at constant molecular weights (Figure S4); radial probability distributions of topologically distinct macromolecules at constant molecular weights (Figure S5); and variation of mean and standard deviation of radial probability distribution of topologically distinct macromolecules with molecular weight (Figure S6).

\end{suppinfo}

\bibliography{achemso-demo}

\end{document}